\documentclass[aip,jcp,reprint,floatfix,longbibliography,nofootinbib]{revtex4-2}
\usepackage[T1]{fontenc}
\usepackage{amsmath,amssymb,graphicx,booktabs,microtype}
\usepackage[colorlinks=true,linkcolor=blue,citecolor=blue,urlcolor=blue]{hyperref}
\newcommand{\uHa}{\,\mu{\rm Ha}}
\newcommand{\Et}{E_{\rm CCSDT}}
\newcommand{\Ept}{E_{\rm CCSD(T)}}
\newcommand{\Eq}{E_{\rm CCSDTQ}}
\newcommand{\Ef}{E_{\rm FCI}}
\begin{document}
\title{Electron correlation beyond CCSD(T) in atomic gausslet bases}
\author{Steven R. White}
\email{srwhite@uci.edu}
\affiliation{Department of Physics and Astronomy, University of California, Irvine, California 92697, USA}
\date{December 6, 2026}

\begin{abstract}
The diagonal approximation to the Coulomb interaction gives a compact Hamiltonian in a large gausslet basis. We study how coupled cluster, the density matrix renormalization group (DMRG), and semistochastic heat-bath configuration interaction (SHCI) use this basis for single-reference atomic states. Transforming an interacting electron pair to the gausslet sites lets us iterate the full coupled-cluster triples equations (CCSDT) with all 869 orbitals of carbon. Full-site DMRG reaches chemical accuracy for the finite Hamiltonian of carbon in 869 orbitals and neon in 216 orbitals. To reach the microhartree scale, we use SHCI and DMRG in smaller natural-orbital bases to estimate the correlation energy beyond CCSDT. For the 869-orbital carbon Hamiltonian, a smaller natural-orbital space suffices for the $1s$ contribution beyond CCSDT. For the 216-site neon Hamiltonian, this contribution still appears to change at larger orbital counts. As orbitals are added, the difference between the estimated ground-state energy and the CCSDT energy converges much faster than either energy separately. Adding this extrapolated difference to full-basis CCSDT gives the full configuration interaction energy of carbon in 869 orbitals with an estimated uncertainty of $4\uHa$. For neon in 216 orbitals the nominal uncertainty is $9\uHa$, with a sensitivity of about $20\uHa$ to the choice of fits.
\end{abstract}

\maketitle

\section{Introduction}

An accurate electronic energy requires convergence in both the one-electron basis and the treatment of electron correlation. Even an exact solution in a small orbital basis misses some of the energy associated with electrons avoiding one another at short distances. Adding orbitals gives the electrons more freedom to avoid one another, but the number of many-electron configurations grows rapidly with the size of the basis. Two correlation methods can then agree closely in the space where both are affordable and still miss an appreciable part of the energy in a larger space.

Gausslets offer a way to enlarge the orbital basis while keeping the Hamiltonian compact. They are localized orthogonal functions for which the Coulomb interaction has an accurate diagonal approximation~\cite{White17,White2026RadialGausslets,White2026AngularGausslets}. In that approximation the repulsion of two electrons is specified by a matrix $V_{xy}$ coupling the occupations of sites $x$ and $y$. A basis of $N$ gausslets therefore needs only order $N^2$ interaction coefficients. Whether this saving carries over to the correlated calculation depends on how the solver applies the interaction.

For a state dominated by one determinant, coupled-cluster theory gives a natural starting point. Singles and doubles (CCSD) describe the correlated motion of pairs, and the exponential wavefunction allows several such pairs to be excited independently~\cite{Purvis1982CCSD}. CCSD(T) adds a perturbative estimate of connected triples~\cite{Raghavachari1989Triples}. Its accuracy for bond and reaction energies near equilibrium has earned it a reputation as the gold standard of quantum chemistry~\cite{Jin2026Canonical}. At higher precision the corrections it leaves out can cancel. In the W4 calculation for CO$_2$, iterating the valence triples lowers the atomization energy by 1.03 kcal/mol, while connected quadruples raise it by 1.04 kcal/mol~\cite{Karton2006W4}. Full CCSDT lets us determine the triples contribution separately, including its effect on the singles and doubles~\cite{NogaBartlett1987CCSDT}.

When several determinants become nearly degenerate, as in a stretched bond, a low-order expansion about one of them can become unreliable~\cite{BartlettMusial2007}. Two alternatives are the density matrix renormalization group (DMRG) and selected configuration interaction (SCI). DMRG orders the orbitals along a chain and controls the accuracy of its wavefunction through the bond dimension~\cite{White1992DMRG,WhiteMartin1999}. SCI builds a variational expansion from determinants strongly coupled to the current state and can estimate the energy contribution of omitted configurations by second-order perturbation theory (PT2)~\cite{Li2018SHCI}.

Both coupled-cluster and DMRG can take advantage of the diagonal gausslet interaction to accelerate calculations. For CCSD, CCSD(T), and full CCSDT, we keep the amplitudes in Hartree--Fock orbitals and use the gausslet representation when applying the Coulomb interaction. Consider the scattering of two excited electrons. We transform the interacting pair to sites, multiply by $V_{xy}$, and transform back. At fixed electron number this saves a factor of order $N$, the basis size, over a dense orbital contraction. The work for this term falls from $O(N^4)$ to $O(N^3)$ in the doubles equations used by both CCSD and CCSD(T), and from $O(N^5)$ to $O(N^4)$ in the iterative triples equations. This is the familiar tensor hypercontraction (THC) of the Coulomb integrals~\cite{Hohenstein2012THC,Parrish2014THCCCSD}. Here the gausslet Hamiltonian supplies the factors directly. Starting from converged CCSD amplitudes, we obtained full CCSDT for all six electrons of carbon in 869 spatial orbitals in 44.5 hours on a desktop computer.

For DMRG, the advantage of a diagonal interaction was already apparent in early gausslet calculations on hydrogen chains~\cite{WhiteStoudenmire2019MultiSliced}. Using each gausslet as a site on the DMRG chain reduces the Coulomb terms to products of local densities. Carbon and neon present a different problem. Their orbitals are arranged on shells, and placing the sites in a chain cuts across angular as well as radial correlations. We ask what accuracy is practical as the bond dimension increases. Direct-site DMRG reaches chemical accuracy for the finite Hamiltonian on all 869 carbon sites and all 216 neon sites.

An alternative to keeping all the gausslet sites is to work in a reduced space of natural orbitals. Many virtual orbitals have very small occupations and can be omitted. We retain the occupied Hartree--Fock space and choose the remaining orbitals by diagonalizing the one-particle density matrix in its orthogonal complement. The resulting Hamiltonian has off-diagonal Coulomb integrals, but many fewer orbitals. Natural-orbital DMRG and selected CI use these integrals directly, without acceleration from the diagonal site interaction. Our coupled-cluster solver keeps the amplitudes in delocalized orbitals and transforms the interacting pair to the site basis, where the diagonal interaction substantially accelerates the pair contraction. The procedure is the same whether we retain the full orbital space or a truncated natural-orbital space. For DMRG the two calculations are substantially different. In one, each gausslet is a site of the chain and the interaction couples site densities. In the other, each retained natural orbital is a site and the entire Hamiltonian is expressed in those orbitals. We use semistochastic heat-bath configuration interaction (SHCI) only in the smaller natural-orbital spaces, where it is practical to build and refine the determinant expansion and evaluate its PT2 correction. A determinant expansion in the full gausslet site basis would be slowly converging and impractical for these atoms, and SHCI uses only the transformed orbital integrals. The computational advantage of the diagonal interaction must therefore be assessed separately for each algorithm.

The natural orbitals also let us combine the strengths of the three methods. For these single-reference atoms, CCSDT can treat correlation in the entire gausslet basis. We can therefore ask a narrower question of DMRG and SHCI. How much correlation energy does CCSDT miss? In a reduced space we estimate the ground-state energy with DMRG or SHCI and subtract the CCSDT energy calculated in exactly the same orbitals. Adding this difference to the full-space CCSDT energy keeps the contribution of the omitted orbitals at the CCSDT level. DMRG and SHCI give independent checks on the correction within a given space. Enlarging that space tests how well the correction carries over to the full basis. In carbon the correction changes by only a few microhartrees while the reduced-space energy is still changing by millihartrees. By extrapolating this correction, we estimate the full configuration interaction (FCI) energy of carbon in all 869 gausslet orbitals with an uncertainty of $4\uHa$.

Section~\ref{sec:hamiltonian} introduces the gausslet Hamiltonian and the protected natural orbitals. In Sec.~\ref{sec:cc} we use the diagonal interaction to carry coupled cluster through iterative triples in the full gausslet basis. Section~\ref{sec:dmrg} compares DMRG on gausslet sites and in natural orbitals, and Sec.~\ref{sec:sci} examines the convergence of SHCI in natural orbitals. In Sec.~\ref{sec:increments} we compare all three solvers in the same orbitals and use their energy differences to estimate full-basis FCI energies. Section~\ref{sec:discussion} discusses the accuracy and limitations of these estimates. The appendices give numerical results and details of the solver calculations.

\section{The Hamiltonian and orbital spaces}\label{sec:hamiltonian}
\subsection{Hamiltonian and orbital transformation}

In an orthonormal gausslet site basis the Hamiltonian we solve has the form
\begin{align}
 H={}&\sum_{xy\sigma} h^\sigma_{xy} c^\dagger_{x\sigma}c_{y\sigma}
       +\sum_x V_{xx}n_{x\uparrow}n_{x\downarrow}
       +\sum_{x<y}V_{xy}n_x n_y ,
 \label{eq:h}
\end{align}
where $n_x=n_{x\uparrow}+n_{x\downarrow}$. The diagonal entry $V_{xx}$ is the repulsion between opposite-spin electrons on site $x$. Equation~\eqref{eq:h} results from the integral diagonal approximation to the Coulomb interaction~\cite{White17,White2026RadialGausslets}. After that approximation, the identity
\begin{equation}
 (pq|rs)=\sum_{xy} C_{xp} C_{xq} V_{xy} C_{yr} C_{ys}
 \label{eq:thc}
\end{equation}
holds exactly for real orbitals with coefficient matrix $C$. For unrestricted orbitals, the coefficients of $p$ and $q$ are those for the spin of the first electron, and the coefficients of $r$ and $s$ are those for the spin of the second. This is the tensor-hypercontraction form~\cite{Hohenstein2012THC,Parrish2013XTHC,Schutski2017THCCC}. The two auxiliary indices run over the $N$ original sites. The model supplies both $V$ and the orbital coefficients, so the rotation introduces no further integral approximation. Fitted THC uses the same product structure with a chosen set of interpolation points. A THC of the triples amplitudes themselves has also been used for the noniterative (T) energy~\cite{Jiang2023THCTriples}.

Our main atomic bases combine radial gausslets with angular grids that are finest in the valence region~\cite{White2026AngularMoments}. Moving outward, the grids have 12, 32, 72, and 32 points per shell, with transitions at 0.06, 0.18, and 3.5 bohr for every nuclear charge $Z$. We supplement the gausslets with Gaussian orbitals to improve the description near the nucleus. The bare Hamiltonian $H_{\rm finite}$ uses the one-electron integrals and diagonal Coulomb interaction in this finite basis. For these shell-dependent bases, including 869-orbital C and 841-orbital Ne, we use $H_0=H_{\rm finite}+X$. Our reference is an atomic Hartree--Fock (HF) calculation in a finer basis of radial gausslets and spherical harmonics. For each spin $\sigma$, we project the occupied orbitals into the finite basis and orthonormalize them to give $Q_\sigma$. In this frame the projected reference Fock operator has occupied columns $Y_\sigma$. The bare Fock operator $F_\sigma$ at the projected density gives $F_\sigma Q_\sigma$, so the required change is
\[
 D_\sigma = Y_\sigma - F_\sigma Q_\sigma .
\]
These columns give the occupied--virtual matrix elements of the correction and, after symmetrization, its occupied--occupied block. We complete the matrix by Hermitian symmetry and set its virtual--virtual block to zero. We average the two spin corrections and retain the rotationally invariant part within the represented $s$, $p$, and $d$ multiplets to obtain $X$. We report energies before adding any constant shift to align the HF total energies. All electrons are active except where we explicitly freeze the $1s$ core.

We also study Ne on three grids with 18 radial shells, using the bare Hamiltonian without Gaussian supplements or $X$. Uniform grids of 12 and 32 points per shell give 216 and 576 sites. Refining only the eight valence shells from 12 to 24 points gives the 312-site grid used for DMRG. Solver errors throughout are measured relative to the ground state of the specified Hamiltonian. For scale, the estimated ground-state energies of 869-orbital C and 216-site Ne lie within 1 mHa and about 26 mHa, respectively, of the tabulated nonrelativistic atomic energies~\cite{Seth2011Atoms}.

\subsection{Protected natural orbitals}

Let $K$ be the number of spatial orbitals we retain from the full basis of $N$ orbitals. To construct a \emph{protected natural-orbital (NO) space}, we first set aside the occupied Hartree--Fock space. For an unrestricted reference this is the combined span of the occupied $\alpha$ and $\beta$ orbitals. We then project this space out of the spin-summed CCSD one-particle density matrix $\gamma$, computed in the full basis with approximate left amplitudes $\lambda=t$. With $P_{\rm occ}$ the projector onto the occupied span and $Q=1-P_{\rm occ}$, we diagonalize $Q\gamma Q$ within the range of $Q$. We add its eigenvectors to the occupied space in decreasing order of occupation until we have $K$ orbitals in all~\cite{TaubeBartlett2005FNO}. In closed-shell neon we also diagonalize the occupied block to order the occupied orbitals by occupation while retaining their full span. At each $K$ the solvers use the same orbital space, reference, and particle and spin sector. The full basis is recovered at $K=N$.

\emph{Use of AI tools.} The author used Anthropic's Claude (Fable 5.2 and Opus 5.5) and OpenAI's Codex (including GPT-6.2 Astra) to develop and test the solver implementations and to coordinate the calculations across machines. Claude helped plan the comparisons, check that the solvers used the same orbital spaces, and assess the extrapolations. Codex checked the reported values against the calculation records, prepared plots from those records, and drafted and revised the manuscript. The energies come from the numerical solvers. For DMRG the plotted energies are expectation values of the original Hamiltonian or extrapolations from those values, as identified in each figure. The author directed the work, chose the accuracy targets, and takes responsibility for the scientific conclusions and the manuscript.

\section{Coupled cluster in the full gausslet basis}\label{sec:cc}
\subsection{Applying the interaction to a virtual pair}

For the doubles equations the particle--particle ladder contains a sum over two virtual orbitals. The triples equations contain a similar sum for each of three virtual pairs~\cite{NogaBartlett1987CCSDT}. To see how to evaluate one such term, fix an occupied triple $ijk$ and the spectator virtual index $c$, and write $A_{ef}=t_{ijk}^{efc}$. One direct Coulomb contribution to the residual is
\begin{align}
 L_{ab}&=\sum_{ef}(ae|bf)A_{ef},\nonumber\\
 B&=C_v A C_v^{\mathsf T},\qquad
 L=C_v^{\mathsf T}(V\odot B)C_v ,
 \label{eq:pair}
\end{align}
where $C_v$ contains the virtual columns and $\odot$ denotes entrywise multiplication. The first transformation puts just the interacting pair on sites. The spectator remains in orbital space. Equation~\eqref{eq:pair} is the same contraction for $K=N$ and $K<N$. In either case $C_v$ has one row per gausslet site and one column per retained virtual orbital of the given spin. For opposite spins the left and right transformations use their respective virtual coefficients. Same-spin exchange follows by antisymmetrization. Equation~\eqref{eq:pair} illustrates the bare interaction. In the full residual, dressing by singles gives different left and right coefficient factors. The occupied-pair contribution to the dressed ladder involving doubles is evaluated separately in factored form.

The difference from ordinary density fitting (DF) can be seen at fixed spectator $c$. For dense three-index factors $D^P_{ae}$ the direct pair action is $\sum_{P=1}^{R}D^P A(D^P)^{\mathsf T}$. Conventional matrix multiplication then costs order $Rv^3$ for $v$ virtual orbitals and $R$ auxiliary functions. In a THC representation with $M$ points, Eq.~\eqref{eq:pair} costs order $Mv^2+M^2v$ instead. If $R$ and $M$ grow proportionally to $v$, summing over the $v$ spectators costs order $v^5$ with the dense DF factors and $v^4$ with THC, per occupied triple. These counts describe the ladder alone. The same reduction is available with fitted THC or further factorization of the DF tensors, as demonstrated for CCSD ladders~\cite{Parrish2014THCCCSD,Pierce2021Robust}. For the gausslet Hamiltonian $M=N$ by construction. The CCSDT solver needs neither a choice of fit rank nor a truncation of $T_3$.

In a carbon timing test with 135 protected natural orbitals, retaining the gausslet factors made the pair contraction 25 times faster than applying exact three-index factors (Appendix, Table~\ref{tab:pair}).

Our implementation packs the independent amplitudes within each spin block and streams occupied-triple blocks from disk. Several spectators can be processed together while each interacting pair retains its full virtual range. Dressed interaction intermediates with a common occupied index are formed once and reused in the terms that consume them. This organization keeps the resident memory below that required for simultaneous full triples amplitudes, residuals, and several iterations of extrapolation history. We retain the unrestricted spin equations for open-shell atoms and can apply the same implementation to equal up- and down-spin reference orbitals.

\subsection{Iterative triples}

We write the correlation energy as a sum of signed increments. The subscript on each $\Delta$ names the step added to the preceding treatment. With all energies evaluated in the same orbital space,
\begin{equation}
 \begin{aligned}
 \Delta_{\rm SD} &= E_{\rm CCSD}-E_{\rm HF},\\
 \Delta_{(T)} &= \Ept-E_{\rm CCSD},\\
 \Delta_T &= \Et-\Ept,\\
 \Delta_{Q^+} &= \Ef-\Et.
 \end{aligned}
 \label{eq:tr}
\end{equation}
Their sum is $\Ef-E_{\rm HF}$. Perturbative triples~\cite{Raghavachari1989Triples} give $\Delta_{(T)}$. Iterating the triples, including the response of the singles and doubles, adds $\Delta_T$. The total change from CCSD to CCSDT is thus $\Delta_{(T)}+\Delta_T$. The final increment, $\Delta_{Q^+}$, includes connected quadruples and all higher ranks.

\begin{figure}[!htbp]
\centering
\includegraphics[width=\columnwidth]{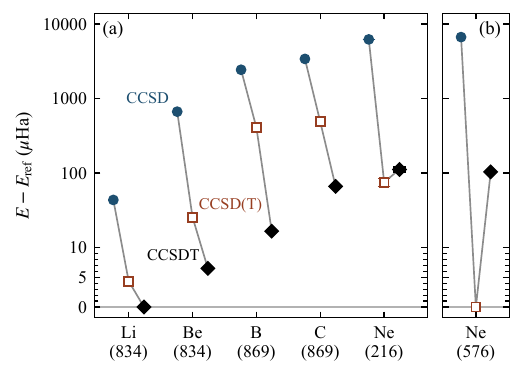}
\caption{Full-basis coupled-cluster energies for Li through C and for Ne on two angular grids. Parentheses give the number of spatial orbitals. (a) The reference is the FCI energy of each Hamiltonian. It is exact for Li and estimated from reduced-space corrections for Be, B, C, and Ne. For Ne (216) each bar uses the same $\pm9\uHa$ allowance based on the tested fits for the matched-orbital reference (Sec.~\ref{sec:increments}). A change in the FCI estimate shifts all three energies together. For Be, B, and C the reference allowances are at most $4\uHa$. (b) For Ne in 576 orbitals we use CCSD(T) as the reference because the full-basis FCI energy is unknown. Both panels use the same vertical scale, linear up to $10\uHa$ and logarithmic above.}
\label{fig:cc-full}
\end{figure}

Figure~\ref{fig:cc-full} shows how closely the three coupled-cluster treatments approach FCI in the full basis. Perturbative triples recover most of the energy missing from CCSD. For Li through C, iterating the triples improves the accuracy further. CCSDT is exact for three-electron Li and reduces the estimated error in carbon by a factor of seven. Neon is the exception. In 216 orbitals CCSD(T) is closer to the estimated FCI energy than CCSDT. Iterating the triples raises the energy on both neon grids, but ranking the two methods in 576 orbitals requires an FCI estimate for that basis.

The cost in carbon comes primarily from the virtual orbitals. Carbon has over two hundred virtual orbitals per occupied orbital of either spin and 5.62 billion independent triples amplitudes. For comparison, the canonical CCSDT calculation of Jin \emph{et al.}~\cite{Jin2026Canonical} for a 104-electron decapentaene dimer had about six virtual orbitals per occupied orbital and took 134 hours on 32 nodes. Other approaches exploit translational symmetry in a uniform electron gas~\cite{Neufeld2023Metals}, local orbital domains in water clusters~\cite{Jiang2025LocalTriples}, or a rank reduction of the triples amplitudes~\cite{Lesiuk2021RankReduced}. Here the factorization comes from the interaction itself.

The carbon calculation used an unrestricted reference with a fixed orientation of the open shell. Streaming the triples from disk made it possible to converge the full equations in under two days on a desktop (Table~\ref{tab:cost}). Moving and packing the carbon amplitudes took about two thirds of the iteration time. We also timed one complete amplitude update for Ne in all 216 orbitals (Table~\ref{tab:pair}). Peak resident memory fell from 85 to 2.6 GiB with the site form, while conventional restricted CCSDT finished the update in 18\% less time. The site solver spent nearly three quarters of its update in single-threaded array operations outside the matrix multiplications. The largest cost was adding blocks with different index orders into residuals and intermediates held in memory.

\begin{table}[!htbp]
\caption{Desktop computing costs for full-space CCSDT. Times are active solver hours for C, starting from saved CCSD amplitudes and including (T), and elapsed hours for Ne. Memory is peak resident memory and disk is allocated scratch, both in GiB.}
\label{tab:cost}
\begin{ruledtabular}
\begin{tabular}{lrrrrr}
Atom & Orbitals & Threads & Hours & Memory & Disk\\ \hline
C & 869 & 8 & 44.5 & 42.9 & 420\\
Ne & 216 & 2 & 1.95 & 2.07 & 38\\
Ne & 576 & 8 & 61.4 & 23.3 & 746\\
\end{tabular}
\end{ruledtabular}
\end{table}

\section{DMRG on gausslet sites and in natural orbitals}\label{sec:dmrg}

\begin{figure}[!htbp]
\centering
\includegraphics[width=\columnwidth]{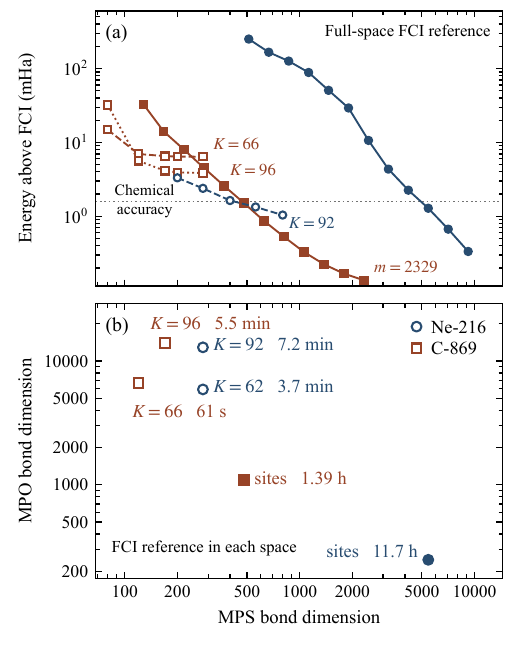}
\caption{DMRG for C (869 sites) and Ne (216 sites). Filled symbols use all gausslet sites and open symbols use $K$ protected natural orbitals. (a) Variational energies relative to the full-space FCI estimate for each atom. The dotted line marks chemical accuracy (1 kcal/mol). (b) Bond dimensions at the first complete sweep within 1 kcal/mol of the FCI estimate in the orbital space being swept. The horizontal axis gives the MPS bond dimension cap. For block2 we give the peak bond dimension of the orbital Hamiltonian MPO. For the site solver we sum the three stored MPO dimensions at each cut and give the largest sum. Labels give the wall time for the two sweep directions, excluding the subsequent energy measurement.}
\label{fig:progress}
\end{figure}

For full-site DMRG we use a two-site solver built on ITensor~\cite{Fishman2022ITensor}. On the gausslet chain the Coulomb part of the matrix product operator (MPO) couples site densities. Increasing the bond dimension $m$ improves the state on this fixed chain. For the natural-orbital calculations in Fig.~\ref{fig:progress} we use block2 with SU(2) spin symmetry~\cite{Zhai2023Block2}. The chain now consists of $K$ protected natural orbitals, and the MPO is built from the transformed one- and two-electron integrals. Both $K$ and $m$ now control the accuracy. Figure~\ref{fig:progress}(a) compares the lowest energies reached on these two paths. We measure the original Hamiltonian in each normalized state. Its energy is an upper bound, including when the state occupies only a subspace of the orbitals.

Direct-site DMRG reached chemical accuracy for carbon in 8.9 hours on 12 threads, including preparation and energy measurement. In neon it took a much larger bond dimension to cross the same threshold. At the largest bond dimensions reached, the site energies lie 0.137 mHa above the finite-basis FCI estimate for carbon and 0.335 mHa above it for neon. Both site energies are below those of the best natural-orbital DMRG states we obtained. At the same $m=280$, enlarging the carbon space from 66 to 96 natural orbitals lowers the variational energy by 2.53 mHa. The 96-orbital state then lies only 0.106 mHa above its own SHCI estimate of FCI, but still 3.87 mHa above the full-space estimate (Sec.~\ref{sec:increments}). Appendix~\ref{app:sites} gives the site ordering, Hamiltonian compression and sweep schedules.

In Fig.~\ref{fig:progress}(b) the bond dimension $m$ counts spin multiplets for block2. In the site solver it counts individual Schmidt states, resolved by the numbers of up- and down-spin electrons. The 216-site Ne basis gives the narrowest MPO in the figure and reaches chemical accuracy at $m=5441$ with all electrons active. Appendix~\ref{app:sites} compares this convergence with that on a finer angular grid (Fig.~\ref{fig:ne-site-count}). Freezing the $1s$ pair lowers this to $m=3219$ on the same sites, with each energy measured relative to FCI estimated for its own Hamiltonian (Appendix, Fig.~\ref{fig:ne216-sweeps}). In both Ne natural-orbital spaces the same accuracy within the retained space is reached at $m=280$. Enlarging the space from 62 to 92 orbitals more than doubles the MPO bond dimension and nearly doubles the sweep time, even with 32 threads in the larger calculation compared with 16 in the smaller one. At $m=400$ the 92-orbital energy already lies 4.05 mHa below the 62-orbital result at $m=800$.

\section{SHCI in natural orbitals}\label{sec:sci}

\begin{figure}[!htbp]
\centering
\includegraphics[width=\columnwidth]{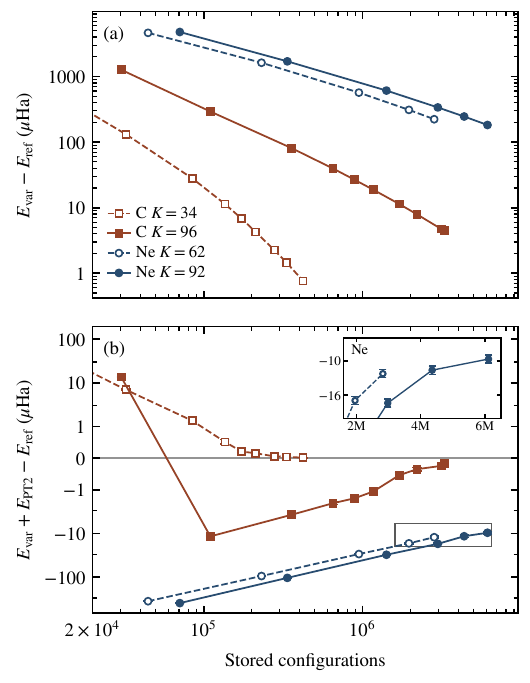}
\caption{SHCI in protected natural orbitals of C (869 gausslet sites) and Ne (216 sites). Each point gives (a) the variational energy and (b) the PT2-corrected energy at one selection threshold. We count stored determinants for C and time-reversal representatives for Ne. The reference is direct FCI for C at $K=34$ and the midpoint of the independent DMRG interval for Ne at $K=62$. For C at $K=96$ and Ne at $K=92$ we use each SHCI sequence's extrapolation to zero PT2 correction. Bars give one PT2 sampling standard error at fixed variational state. The scale in (b) is linear within $1\uHa$ of zero and logarithmic beyond. The inset enlarges the boxed region on linear axes.}
\label{fig:sci}
\end{figure}

We use Arrow to perform SHCI~\cite{Li2018SHCI} in the protected natural orbitals. Arrow uses the transformed integrals to select determinants and diagonalize the Hamiltonian in their span. The semistochastic PT2 step estimates the energy contribution from determinants outside that span. Figure~\ref{fig:sci} shows both energies as we lower the selection threshold in carbon and neon. For carbon in 34 orbitals we can follow the convergence against direct FCI. With about 85\,000 determinants PT2 reduces the error from $28\uHa$ to $1.4\uHa$, and the corrected energy approaches FCI from above.

In neon the corrected energy approaches the 62-orbital DMRG estimate from below. Even at the tightest threshold it lies $12\uHa$ below that estimate, while the sampling error in PT2 is only $0.7\uHa$. The inset shows this residual drift as the expansion grows. In the two larger spaces the reference energy itself comes from SHCI, so the curves there measure convergence toward the extrapolation.

The size of the determinant expansion limits how far we can enlarge the orbital space at a given selection threshold. The neon calculations in 62 and 92 orbitals used 41 and 122 GiB of peak memory and took 12 and 96 core-hours, respectively. At 140 orbitals the tightest variational expansion required 250 GiB. The complete run, including repeated PT2 evaluations, used 296 core-hours.

\section{Combining solvers to estimate full-basis FCI energies}\label{sec:increments}
How many orbitals do we need to recover the correlation that full-basis CCSDT misses? We first compare CCSDT, DMRG, and SHCI in the same orbitals, where their energy differences arise entirely from the correlation treatment. We then follow the missing correlation as we add orbitals.

\subsection{Three solvers in the same orbitals}

The 62-orbital neon calculation of Fig.~\ref{fig:sci} lets us compare all three solvers for the same ten-electron singlet. Extrapolating SHCI to zero PT2 correction and DMRG in the discarded weight gives about $-0.10$ mHa of correlation beyond CCSDT in both cases. CCSDTQ lies $13$--$14\uHa$ below the DMRG estimate of FCI here. At $K=33$ it lies about $5\uHa$ above the estimate, so the residual after quadruples can have either sign. Table~\ref{tab:remainder} gives the variational DMRG bound and both extrapolated estimates.

The two variational methods can also be combined at the level of the wavefunction. In the 62-orbital calculation, compressing a selected-CI expansion into an initial matrix product state reduced the time DMRG needed to reach millihartree accuracy. Appendix~\ref{app:nos} compares this start with one based on the HF determinant.

\subsection{Transferring correlation increments to the full space}

The neon comparison gives the correlation missing from CCSDT within one orbital space. How much does this difference change as we add orbitals? We write $\Delta_X(K)$ for an increment from Eq.~\eqref{eq:tr} evaluated in $K$ protected orbitals. Following the usual practice of evaluating higher-order correlation in a smaller basis~\cite{deOliveira1999Affinities}, we estimate the full-basis energy by
\begin{equation}
 \Ef(N)\simeq\Et(N)+\Delta_{Q^+}(K).
 \label{eq:rem}
\end{equation}
The error in this transfer is just the change in $\Delta_{Q^+}$ between $K$ and $N$. When CCSDTQ is available we can follow the quadruples increment $\Delta_Q=\Eq-\Et$ separately,
\begin{align}
 \Delta_{Q^+}(K)=\Delta_Q(K)+[\Ef(K)-\Eq(K)] .
 \label{eq:quad}
\end{align}
Even if CCSDTQ agrees closely with FCI at one $K$, the quadruples increment itself can still change as orbitals are added.

\begin{figure}[!htbp]
\centering
\includegraphics[width=\columnwidth]{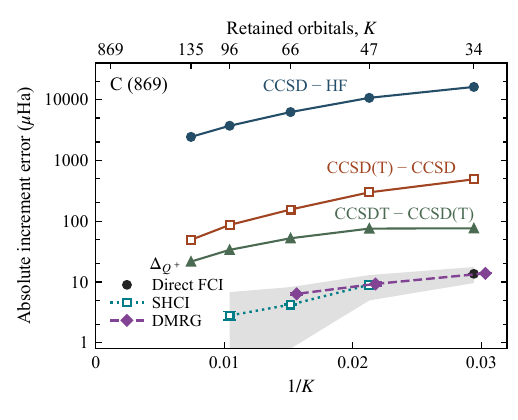}
\caption{Orbital convergence of the correlation increments in carbon. Each curve gives $|\Delta_X(K)-\Delta_X(869)|$ for the indicated energy difference in $K$ protected natural orbitals. The full-basis increments through CCSDT are calculated directly. For $\Delta_{Q^+}$ we subtract CCSDT in the same orbitals from direct FCI ($K=34$, black circle), extrapolated SHCI ($K=47,66,96$, teal squares), or extrapolated DMRG ($K=33,47,66$, purple diamonds). Bars show fixed-space numerical allowances. DMRG symbols at shared $K$ are offset slightly for clarity. The gray band varies the reference extrapolated from the two largest SHCI spaces, $\Delta_{Q^+}(869)=-66.25\pm4\uHa$. At $K=96$ it reaches zero.}
\label{fig:orbital-steps}
\end{figure}

Figure~\ref{fig:orbital-steps} shows the advantage of starting from full-basis CCSDT in carbon. At 34 orbitals the CCSD correlation energy still falls short of its full-basis magnitude by 16 mHa, but direct FCI in those same orbitals already recovers most of the correlation beyond triples. Adding the 34-orbital FCI minus CCSDT difference to the 869-orbital CCSDT energy brings carbon within about $14\uHa$ of our full-basis FCI estimate. Enlarging just the space used for this correction to 66 orbitals reduces the discrepancy to about $4\uHa$, comparable to the uncertainty of the full-basis reference. DMRG and SHCI agree within the DMRG fit allowance at 47 orbitals. At 66 orbitals the variational selected-CI energy already lies below the DMRG extrapolation, and the extrapolated estimates differ by $2.13\uHa$. We therefore use SHCI for the orbital extrapolation.

Before calculating carbon in 96 orbitals, we used the 47- and 66-orbital SHCI results to predict its beyond-triples correction with a line in $1/K$. Adding 30 orbitals to the 66-orbital space lowered the estimated FCI energy by 2.58 mHa. Yet the predicted correction was only $2.2\uHa$ more negative than the one we then calculated. CCSDT accounts for nearly all the energy gained on enlarging the space, as the two energy curves in Fig.~\ref{fig:changes}(a) show. For the final estimate in Table~\ref{tab:full-fci} we use the line through 66 and 96 orbitals.

\begin{figure}[!htbp]
\centering
\includegraphics[width=\columnwidth]{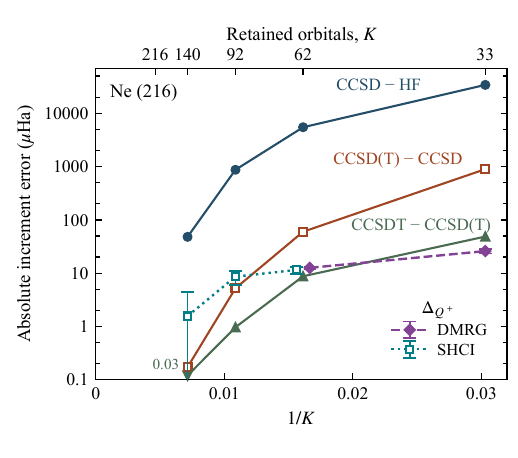}
\caption{Orbital convergence of the correlation increments for 216-site neon, as in Fig.~\ref{fig:orbital-steps}. For $\Delta_{Q^+}$, the purple dashed line joins DMRG estimates (filled diamonds) and the teal dotted line joins Arrow SHCI estimates (open squares). Each uses CCSDT in the same orbitals. Heights are relative to $\Delta_{Q^+}(216)=-111.55\uHa$, extrapolated from the three SHCI points. With that reference held fixed, DMRG bars span the selected discarded-weight fits ($K=33$) or cutoff and bond-dimension estimates ($K=62$). SHCI bars show the near-zero-PT2 fit allowances. At 140 orbitals this interval reaches zero on the absolute-error scale. The two $K=62$ symbols are offset for clarity. The downward triangle marks the iterative-triples error below the axis limit.}
\label{fig:ne-errors}
\end{figure}

Figure~\ref{fig:ne-errors} shows the same increments for 216-site neon. At 92 orbitals the CCSD correlation energy still lacks $0.87$ mHa, while the iterative triples increment is within $1\uHa$ of its full-basis value. For the correlation beyond triples we tested the orbital extrapolation by predicting the 140-orbital result from 62 and 92 orbitals. The SHCI correction was $5\uHa$ more negative than the $1/K$ prediction. The slope of the central SHCI estimates in $1/K$ roughly triples from the first interval to the second (signed values in Table~\ref{tab:remainder}). The small final height in Fig.~\ref{fig:ne-errors} partly reflects the inclusion of that point in the fitted reference. Including the 140-orbital point shifts the full-space estimate by $5.1\uHa$. The nominal $9\uHa$ error bar in Table~\ref{tab:full-fci} uses the SHCI fits nearest zero PT2 correction. Including the wider SHCI fit windows gives a sensitivity of $21\uHa$. Full-site DMRG independently gives a correction of $-105\pm66\uHa$ (Table~\ref{tab:remainder}).

\begin{table}[!htbp]
\caption{Estimated all-electron ground-state energies in the full gausslet bases. The beyond-triples correction is added to full-basis CCSDT. Carbon uses $H_0=H_{\rm finite}+X$ without a constant HF energy shift. Neon uses the bare $H_{\rm finite}$. Parentheses give the nominal fit uncertainties in the last digit.}
\label{tab:full-fci}
\begin{ruledtabular}
\begin{tabular}{lrrr}
Atom ($N$) & $\Et$ (Ha) & $\Delta_{Q^+}$ ($\mu$Ha) & Est.\ $\Ef$ (Ha) \\
\hline
C triplet (869)  & $-37.844454$  & $-66.25$  & $-37.844520(4)$ \\
Ne singlet (216) & $-128.911654$ & $-111.55$ & $-128.911766(9)$ \\
\end{tabular}
\end{ruledtabular}
\end{table}

The iterative triples increment $\Delta_T$ gives a test of this transfer for which we know the full-basis answer. For three-electron Li, CCSDT on the ground-state root gives FCI in any orbital space. Adding $\Delta_T$ from just 108 orbitals to full-basis CCSD(T) recovers the full lithium energy to $0.27\uHa$. In carbon $\Delta_T$ at 135 natural orbitals is still $22\uHa$ too negative. Extrapolations made before the full-basis CCSDT calculations missed the carbon and boron triples increments by less than $3\uHa$ each.

For four-electron Be, quadruples give FCI within each space. The remainder above triples changes by less than a tenth of a microhartree between the two largest spaces, even though the triples increment is still several microhartrees from convergence. In B, direct FCI also gives a slowly varying remainder, with fits to the reduced spaces giving about $-15$ to $-17\uHa$ in the full basis.

Two increments can also cancel as the orbital space grows. In 841-orbital neon on the shell-dependent angular grid, going from 43 to 59 orbitals changes the iterative triples and quadruples increments by about $23\uHa$ in opposite directions, leaving their sum within $1\uHa$ of its previous value. The finer uniform grid likewise changes the full-basis triples increment (Fig.~\ref{fig:cc-full}). The correlation beyond triples in that basis remains undetermined.

\subsection{Correlation of the $1s$ pair}\label{sec:core}

When calculating molecular potential energy curves we often freeze the core electrons because much of the resulting error cancels between geometries. Can freezing the core also help us recover the total energy with all electrons active? Here the cancellation we seek is between the all-electron and frozen-core corrections beyond triples as we enlarge the natural-orbital space. If their difference converges early, only the frozen-core calculation needs the larger space.

Let $E(K)$ denote the ground-state energy in $K$ orbitals and $E_T(K)$ the CCSDT energy in the same orbitals. We obtain $E(K)$ by direct diagonalization where feasible and otherwise estimate it with SHCI or DMRG. We calculate $E_T(N)$ directly in the full orbital space and write the correction to it as a limit over $K$,
\begin{align}
 E(N)
 &= E_T(N)+\lim_{K\to N}\big[E(K)-E_T(K)\big] \nonumber\\
 &= E_T(N)+\lim_{K\to N}\Delta_{Q^+}(K) \nonumber\\
 &= E_T(N)+\lim_{K\to N}\Big\{\Delta_{Q^+}^{\rm FC}(K) \nonumber\\[-2pt]
 &\hspace{23mm}+\big[\Delta_{Q^+}(K)-\Delta_{Q^+}^{\rm FC}(K)\big]\Big\},
 \label{eq:core-parts}
\end{align}
where
\begin{equation}
 \Delta_{Q^+}^{\rm FC}(K)=E^{\rm FC}(K)-E_T^{\rm FC}(K).
\end{equation}
Both energies on the right use the same $K$ orbitals as the all-electron calculation, with $1s$ held doubly occupied in both. The last line of Eq.~\eqref{eq:core-parts} adds and subtracts this frozen-core increment. The difference in square brackets is the contribution of correlating $1s$ beyond CCSDT,
\begin{equation}
 \Delta_{Q^+}^{\rm core}(K)=\Delta_{Q^+}(K)-\Delta_{Q^+}^{\rm FC}(K).
 \label{eq:core-remainder}
\end{equation}
If the core contribution converges in a smaller orbital space than the frozen-core increment, we can estimate the total energy by
\begin{equation}
 E(N)\simeq E_T(N)+\Delta_{Q^+}^{\rm FC}(K_{\rm large})
                   +\Delta_{Q^+}^{\rm core}(K_{\rm small}).
 \label{eq:core-estimate}
\end{equation}
Only the frozen-core calculation beyond triples then needs the larger space.

\begin{figure}[!htbp]
\centering
\includegraphics[width=\columnwidth]{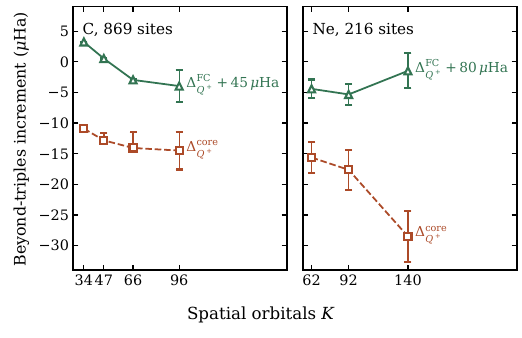}
\caption{Frozen-core and core contributions to the correlation beyond CCSDT in $K$ protected orbitals, including $1s$. The frozen-core curves (triangles) are shifted up by $45\uHa$ for C and $80\uHa$ for Ne. The core curves (squares) give $\Delta_{Q^+}-\Delta_{Q^+}^{\rm FC}$ on the same scale. Bars show numerical sensitivities. For C they include the frozen-core FCI residuals and, for the core contribution, the available all-electron DMRG checks. For Ne the SHCI fit and CCSDT allowances are combined in quadrature.}
\label{fig:core-transfer}
\end{figure}

Figure~\ref{fig:core-transfer} shows the two increments in Eq.~\eqref{eq:core-estimate} as we increase $K$. The change in the core curve between two points gives the correction we miss if we stop the all-electron calculation at the smaller $K$.

In C we use the most tightly bound occupied $\beta$ orbital of the 34-orbital unrestricted HF reference as the spatial $1s$ orbital. We freeze it doubly occupied, leaving four active electrons. We keep the same core orbital in all larger spaces and include its energy and its Coulomb and exchange fields in the frozen-core Hamiltonian. We can then use direct FCI for the valence calculation at 96 orbitals. Restoring the core contribution from 66 orbitals reproduces the all-electron result to $0.43\uHa$, within the few-microhartree numerical uncertainty. Thus in this test the six-electron calculation beyond triples can be confined to the smaller space.

In Ne the two curves move in opposite directions between 92 and 140 orbitals. The frozen-core increment rises by $3.8\uHa$ while the core contribution falls by $10.9\uHa$. Using both increments at 92 gives an energy $7.0\uHa$ above the 140-orbital result by central values. Extending only the frozen-core calculation removes the partial cancellation and leaves the energy $10.9\uHa$ too high. The core contribution thus appears to change at larger orbital counts in 216-site Ne than in 869-orbital C, although the Ne change is comparable to the sensitivity to the wider SHCI fit windows. The two Hamiltonians also represent the core differently. Carbon has a shell-dependent angular grid, near-nucleus supplements, and the HF correction $X$. The neon calculation has 12 points on every shell and uses the bare Hamiltonian without supplements.

\section{Discussion and conclusions}\label{sec:discussion}

In these atoms the question of orbital convergence has a different answer for the total energy, the iterative triples and the correlation still missing from CCSDT. For a given gausslet Hamiltonian, the natural orbitals concentrate much of the correlation in a small space. Once DMRG has converged in that space, lowering the energy further requires adding orbitals. The site calculation could retain every orbital and reached lower variational energies in both carbon and neon. In the full orbital space either representation would give the same exact energy. For a correction of a few microhartrees the same small space serves a different purpose. Solving it accurately with two methods lets us isolate, check and then follow a small energy difference as orbitals are added.

The MPO bond dimension also limits how many natural orbitals we can afford. At a cut with $D$ operator channels and $m$ block states, storing the renormalized operators takes order $D m^2$ numbers before symmetry reductions. At the two neon crossings with $m=280$ in Fig.~\ref{fig:progress}(b), peak resident memory rose from 8.1 to 31.9 GiB as the orbital count increased from 62 to 92. Peak working disk sampled over the runs through $m=800$ rose from 23 to 39 GiB. These are costs of the implementation as run, including its differing thread counts. An attempt to use all 216 natural orbitals exhausted 320 GiB during setup, before the first sweep. The compact site MPO allowed us to treat that same Hamiltonian on all 216 sites.

Coupled cluster through full triples made the greatest use of the diagonal gausslet interaction in the largest bases tested. Transforming only the interacting pair to sites lets us keep every virtual orbital. Fitted THC offers the same reduction in the cost of pair scattering. A comparison of complete CCSDT runs would also have to match the energy error from the fit.

The favorable setting for coupled cluster matters. These are single-reference states of atoms with few occupied orbitals. Strong correlation can require many excitation ranks, and adding a rank in a many-electron system can be prohibitive. Selected CI and DMRG offer different ways to refine the state, each with its own limits on memory or bond dimension. The clearest evidence for combining the methods here is the scale of the measured increments. A large-basis CC calculation carries the orbital dependence common to both energies, and a compact variational calculation with an independent check resolves the smaller contribution beyond it. Neon shows why that contribution should be examined at several orbital counts even when its sum looks stationary.

\begin{acknowledgments}
This work was supported by the U.S. National Science Foundation under Grant No.~DMR-2412638. The author thanks OpenAI for research access to Codex and Anthropic for discounted research access to Claude. Cluster calculations ran on HPC3, with computing and storage provided by the Research Cyberinfrastructure Center at the University of California, Irvine.
\end{acknowledgments}

\section*{Author Declarations}
\subsection*{Conflict of Interest}
The author has no conflicts to disclose.

\subsection*{Author Contributions}
\textit{Steven R. White} contributed conceptualization, methodology, formal analysis, supervision, funding acquisition, and writing (review and editing).

\section*{Data Availability}
The numerical data supporting the figures and tables are available from the corresponding author upon reasonable request.

\appendix
\section{Coupled-cluster calculations and orbital extrapolation}

We measure the time saved by using the gausslet interaction in the CCSDT pair contraction and test how accurately correlation increments calculated in smaller orbital spaces reproduce their full-basis values.

\subsection{Cost of a virtual-pair contraction and a full CCSDT update}

To isolate the saving in Eq.~\eqref{eq:pair}, we applied the carbon interaction to the same opposite-spin pair-amplitude matrix, holding the third virtual index fixed. For the three-index form we diagonalized the full site interaction $V$ and absorbed the square roots of all its eigenvalues into the orbital products. This gives the same interaction in the two representations. Table~\ref{tab:pair}(a) measures the cost of applying each after its factors have been formed. We process 64 auxiliary functions at a time. At $K=135$ the factors occupy 7.5 MiB in site form and 231 MiB in three-index form.

\begin{table}[!htbp]
\caption{Two CCSDT timing comparisons. (a) One opposite-spin virtual-pair contraction on one Apple M2 Max thread. Both routes use identical carbon orbital spaces at each $K$ chosen for timing. The site form sums over all 869 sites and the three-index form uses all 869 auxiliary functions. Times are medians over nine alternating batches after setup. (b) One complete amplitude update for all-electron Ne (216 orbitals), starting from identical amplitudes with nonzero triples. Both solvers were allocated eight threads on the same Xeon W-2150B. Memory is peak resident memory.}
\label{tab:pair}
\begin{ruledtabular}
\begin{tabular}{rrrr}
\multicolumn{4}{l}{(a) C, time per pair contraction}\\
 $K$ & Site (ms) & Three-index (ms) & Time ratio \\ \hline
 65 & 0.867 & 4.95 & 5.71 \\
 96 & 1.20  & 14.37 & 12.0 \\
 135 & 1.69 & 42.87 & 25.3 \\[3pt]
\multicolumn{4}{l}{(b) Ne, time and memory per update}\\
\multicolumn{2}{l}{Solver} & Time (min) & Memory (GiB)\\ \hline
\multicolumn{2}{l}{PySCF RCCSDT} & 27.9 & 85.1\\
\multicolumn{2}{l}{Site form} & 34.1 & 2.55\\
\end{tabular}
\end{ruledtabular}
\end{table}

The speedup in Table~\ref{tab:pair}(a) grows as more virtual orbitals participate in the scattering of a pair. How much does this save in a complete iteration? For Ne, dense matrix products took about 24 minutes in conventional restricted CCSDT and only 4 minutes in the site solver. But the conventional solver spent most of its time in those products, which can use several cores. The site solver spent 25 minutes just packing, weighting, and adding amplitude blocks on one core. The largest cost was adding a block into an array held in memory when the two had different index orders. This explains why the conventional update finished first in Table~\ref{tab:pair}(b).

For the large bases considered here, the more important saving is in memory. Conventional PySCF kept the dense orbital integrals in memory. The site solver kept the gausslet factors and read the triples amplitudes from disk one occupied-triple block at a time. The conventional Ne update alone exceeded the 64 GiB of memory available on the desktop used for the full site-form calculation. The price of keeping all the virtual orbitals this way is the disk space for the amplitudes and the time to move and rearrange them (Table~\ref{tab:cost}).

We timed each solver once, using PySCF 2.13.1 for the restricted calculation. Both updates used double precision and excluded integral preparation, DIIS, and checkpointing. A separate two-thread job shared the workstation for most of the site update and about half of the restricted update. The largest absolute difference between corresponding updated amplitudes was below $4\times10^{-16}$ in every spin block.

We checked the factorized residuals against conventional PySCF contractions~\cite{Sun2020PySCF} for arbitrary amplitudes in both spin orientations. The converged energies agreed to numerical precision in reduced Be and C spaces. For full-space C and 576-orbital Ne we required two successive iterations with energy changes below $10^{-7}$ Ha and denominator-preconditioned amplitude updates of norm below $10^{-6}$.

\subsection{Tests of orbital extrapolation}
For Be, where CCSDTQ gives FCI, $\Delta_{Q^+}$ changes by only $0.04\uHa$ from 68 to 91 orbitals. In B, direct FCI gives a change of $0.28\uHa$ from 43 to 52 orbitals.

\begin{figure}[!htbp]
\centering
\includegraphics[width=\columnwidth]{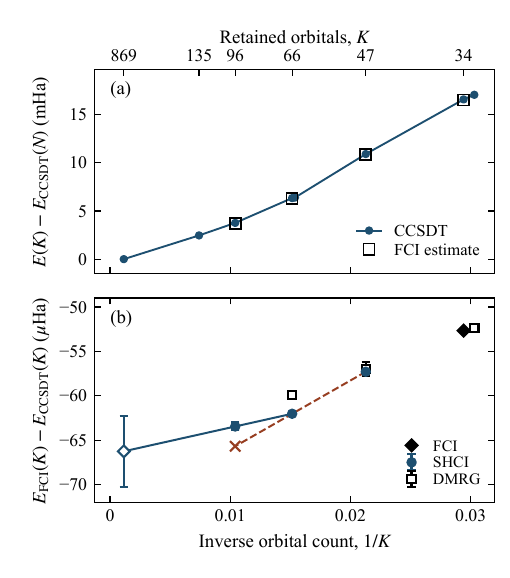}
\caption{Orbital convergence of carbon in its $N=869$ gausslet basis. (a) CCSDT and estimates of FCI relative to full-space CCSDT. At this scale the two energies nearly coincide. (b) Their difference in identical orbitals, with direct FCI at $K=34$. The cross shows the prediction at 96 from the dashed line through 47 and 66. The solid line through 66 and 96 gives the full-space estimate (open diamond). Bars on compact estimates give fixed-space fit allowances. The full-space bar includes orbital extrapolation.}
\label{fig:changes}
\end{figure}

Figure~\ref{fig:changes} shows why we extrapolate the beyond-triples correction in carbon. In panel (a), the CCSDT and estimated FCI energies fall together as orbitals are added and nearly coincide on the millihartree scale. Panel (b) resolves their difference, $\Delta_{Q^+}(K)$, on the microhartree scale. We use the 47- and 66-orbital results to predict this difference at 96 orbitals, where we can test it directly.

At $K=96$ we used the same Hamiltonian for unrestricted CCSDT and SHCI, with ten selection thresholds from $10^{-3}$ to $9.5\times10^{-6}$ Ha. We extrapolated SHCI to zero PT2 correction before comparing its energy with the orbital prediction. Including the 47-orbital point in the final fit or fitting against the missing CCSD(T) correlation changes the estimate by at most $4\uHa$, the nominal error bar in Fig.~\ref{fig:changes}(b).

\section{DMRG on the gausslet sites}\label{app:sites}

We describe the ordering, Hamiltonian compression and sweep schedule used in our ITensor calculations on the full gausslet chain. For Ne we compare the effect of freezing the $1s$ pair with that of refining the angular grid and describe how we estimate the energy still missing on 216 sites.

\subsection{Site ordering and initial determinant}
Each spatial orbital is a site with four possible occupations. We order the radial shells from the nucleus outward and reverse the angular order on alternate shells. Where successive shells use the same grid, the last site of one and the first of the next then point in the same direction. For C and 216-site Ne we obtain the angular order by sorting the components of a Fiedler vector of the shell graph. Its edges have weights $|h_{ij}|$, and the vector belongs to the second-lowest eigenvalue of the graph Laplacian. In Ne this eigenvalue is degenerate. We choose one vector on shell 11 and use the resulting angular order on every shell, with the alternating reversal. In C we first average $|h_{ij}|$ over regular shells of the same grid size. The Gaussian supplements enter at their radii, preserving the alternation among regular shells. The eight refined shells of 312-site Ne use the coiflet ordering of the 24-point McLaren grid.

We form a matrix product state (MPS) from the occupied HF orbitals in this site order. The carbon determinant fits at $m=64$. The neon determinant is more entangled across the site cuts. We first convert it at $m=1024$, then truncate it in a single outward pass and normalize. For Ne this gives a starting cap of $m=512$, the smallest tested that kept the truncated determinant within 0.3 Ha of HF.

\subsection{Hamiltonian compression and DMRG sweeps}
One can represent Eq.~\eqref{eq:h} by a single Hermitian MPO. ITensor also supports a sum of MPOs~\cite{Fishman2022ITensor}. In our site solver we store three operators, the density interaction $W$ and one hopping operator $T_\sigma$ for each spin. We write
\[
 H=W+\sum_{\sigma}(T_\sigma+T_\sigma^\dagger),
\]
where $T_\sigma$ contains the strictly upper triangle of $h^\sigma$ and half its diagonal. The two-site eigensolver applies the reverse hops by taking the adjoint with the same left and right environments. Thus each spin needs only one set of hopping environments to store and update. This use of Hermiticity is also available in TeNPy~\cite{TeNPyHermitianMPO}.

For the long-range couplings we use the successive singular value decompositions of sliced-basis DMRG~\cite{StoudenmireWhite2017,WhiteStoudenmire2019MultiSliced}. At each cut we compress the coefficients connecting sites on opposite sides, separately for $h$ and $V$. The discarded sum of squared singular values per step is below $10^{-8}$ Ha$^2$ for $h$ and $10^{-6}$ Ha$^2$ for $V$. On-site terms enter directly.

The three-operator form also simplifies the local contraction. Between its endpoints a density coupling carries the identity on each intervening site, and a hop carries the fermion parity operator. After separating terms that begin or end at an interior site, the remaining tensor of each MPO factors into a matrix on the MPO bonds times one operator on the site. We extract these factors by an SVD on the physical indices (relative squared-weight cutoff $10^{-8}$) and contract them separately in the two-site update. Table~\ref{tab:site-settings} gives the stored MPO dimensions for the search and the final energy evaluation, together with the sweep schedules.

\begin{table}[!htbp]
\caption{All-electron two-site DMRG in the full basis. The MPO entries are peak bond dimensions of the up-spin hopping, down-spin hopping, and density operators, in that order. A sweep visits every bond in both directions. The first bond cap is level 1, with $m_{\ell+1}=\lceil1.3m_\ell\rceil$. The sweep counts cover the states reported here.}
\label{tab:site-settings}
\begin{ruledtabular}
\begin{tabular}{lrr}
 & C (869 sites) & Ne (216 sites)\\ \hline
Search MPOs & 403, 403, 288 & 94, 94, 63\\
Energy evaluation MPOs & 437, 437, 437 & 110, 110, 110\\ \hline
First sweep cap $m_1$ & 128 & 512\\
Levels with 3 sweeps each & 1--2 & 1--3\\
Levels with 2 sweeps each & 3--12 & 4--9\\
Levels with 1 sweep each & --- & 10--12\\
\end{tabular}
\end{ruledtabular}
\end{table}

We continue from the last MPS at each cap. At each bond we optimize the two-site tensor with a single Lanczos pass of up to seven vectors in double precision. After each two-site minimization we pool the Schmidt values across spin and particle-number sectors and keep the fewest states for which the relative sum of discarded squared singular values is at most $10^{-12}$, subject to the cap $m$ on every bond. The discard can exceed the cutoff when the cap binds.

After each sweep we normalize the all-electron MPS and evaluate Eq.~\eqref{eq:h} with both coefficient cutoffs set to zero. This gives a variational energy for the original Hamiltonian. The final local Ritz value uses the compressed Hamiltonian and precedes the last state truncation.

\subsection{Freezing the $1s$ pair on the full site grid}
\begin{figure}[!htbp]
\centering
\includegraphics[width=\columnwidth]{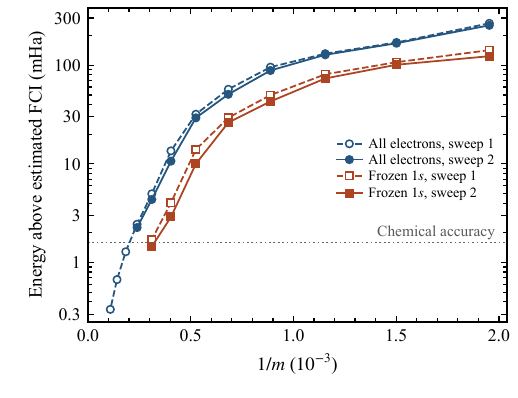}
\caption{Full-site DMRG on the same 216 Ne sites with ten electrons (circles) or with the $1s$ pair frozen (squares). Each energy is measured from the estimated ground-state energy of its own Hamiltonian. Open and filled symbols give the first and second sweeps at each $m$. Increasing $m$ takes the calculation to the left. The horizontal line marks chemical accuracy (1.6 mHa). Frozen-core energies through $m=1464$ use projected states. At larger $m$ the energies use unprojected states. All omit the penalty.}
\label{fig:ne216-sweeps}
\end{figure}

Figure~\ref{fig:ne216-sweeps} asks how much bond dimension Ne needs to reach chemical accuracy when the $1s$ pair is frozen. Both calculations use the same 216 sites. We measure each energy from the estimated ground-state energy of its own Hamiltonian, so the separation of the curves reflects convergence with $m$. Freezing the HF $1s$ pair leaves eight valence electrons. The core supplies its determinant energy and the one-body field $2J_{1s}-K_{1s}$. To keep the valence electrons out of the core orbital during the search we add $30\,000\,{\rm Ha}\sum_\sigma n_{1s,\sigma}$. We omit this penalty from every reported energy. For an explicitly projected energy we apply $1-n_{1s,\sigma}$ for each spin in turn, normalize the resulting MPS, and evaluate the frozen-core Hamiltonian.

After each spin projection we compress without a bond cap, dividing a total discarded weight of $10^{-12}$ equally among the bonds. At $m=666$ this changed the projected energy by only $0.05\uHa$ compared with nearly lossless projection. We check the residual $1s$ occupation with a bond-dimension-four number operator for each spin.

The frozen-core reference energy in Fig.~\ref{fig:ne216-sweeps} is $-128.845477$ Ha. We obtained it by adding $\Delta_{Q^+}^{\rm FC}$, extrapolated from $K=62$ and 92 in the inverse number of active orbitals, to full-space frozen-core CCSDT.

With the core frozen we made two sweeps per cap, starting at $m=512$ and increasing the cap as in Table~\ref{tab:site-settings}. The sweeps were stopped when the energy reached chemical accuracy. This occurred on the second sweep at $m=3219$, where the unprojected energy was 1.45 mHa above the frozen-core reference. On the earlier states evaluated both ways, projection lowered the energy by only $7$--$14\uHa$. The final unprojected state had a residual core occupation of $3.3\times10^{-9}$ electrons.

The all-electron calculation needed two further increases in bond dimension to reach chemical accuracy at $m=5441$. Avoiding those larger sweeps accounts for most of the frozen-core time saving. At matched caps from 866 through 3219 on the same hardware, frozen-core bond updates took 91\% of the all-electron time. Cumulative bond-update times to chemical accuracy were about 13 hours with the core frozen and 41 hours with all electrons active, although the two runs used different hardware for some sweeps.

\subsection{Angular resolution and convergence in Ne}
\begin{figure}[!htbp]
\centering
\includegraphics[width=\columnwidth]{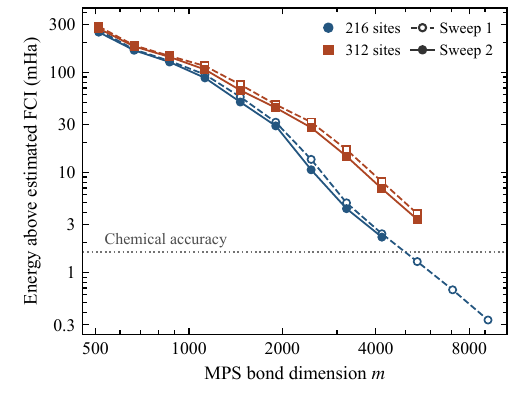}
\caption{All-electron Ne DMRG on two angular grids. Each point gives the energy evaluated with the original Hamiltonian after a complete sweep, relative to the estimated FCI energy on that grid. On 216 sites the reference is $-128.911766$ Ha (Table~\ref{tab:ne-fit}). The 312-site reference ($-128.923921$ Ha) uses CCSD(T) on 312 sites plus the estimate of the beyond-(T) correction available on 216 sites when the run began. Both runs start at $m=512$ and increase $m$ by a factor of 1.3. The 216-site run used an extra sweep at each of the first three bond dimensions.}
\label{fig:ne-site-count}
\end{figure}

Doubling the angular grid from 12 to 24 sites on radial shells 7 through 14 increases the Ne basis from 216 to 312 sites. Figure~\ref{fig:ne-site-count} shows what this refinement costs in bond dimension. The energy errors are close at small $m$, but separate as chemical accuracy is approached. At $m=5441$ the first sweep reaches chemical accuracy on 216 sites. On 312 sites the gap after the same sweep is about three times as large. After the second and final sweep the energy is 3.40 mHa above the reference obtained by transferring the 216-site beyond-(T) correction.

For an independent estimate of the 216-site ground-state energy we use the energy after the first complete sweep and sum the relative discarded weights over the return pass, $w=\sum_b w_b$. Extrapolating the last two energies linearly to $w=0$ lowers the energy by $0.33$ mHa. We take one fifth of that distance as an empirical uncertainty. Table~\ref{tab:remainder} gives both the variational upper bound and the extrapolation.

As a check on the discarded-weight extrapolation, we also extrapolate the energy to zero clipped variance~\cite{Silvester,White2026AngularGausslets}. To form the clipped variance estimate $Y_{90}$, we sample configurations $x$ from $|\psi(x)|^2$, compute the squared deviation of each local energy $(H\psi)(x)/\psi(x)$ from the measured energy, and average the smallest 90\% of these values. A line through the last two energies versus $Y_{90}$ gives an intercept $79\uHa$ below the discarded-weight result. The choice of extrapolation variable thus matters even at the largest bond dimensions.

On 312 sites, a line through the second-sweep energies at the two largest $m$ gives a $w=0$ intercept 0.12 mHa below the CC-based reference in Fig.~\ref{fig:ne-site-count}. The empirical uncertainty is 0.70 mHa. Including the preceding two bond dimensions lowers the intercept by a further 1.89 mHa, so this agreement is sensitive to the fitting window.

We conclude that full-site DMRG calculations near chemical accuracy are feasible but challenging for the Ne atom in accurate gausslet bases. Coupled cluster and the hybrid approaches are much more efficient for reaching chemical accuracy and beyond in Ne.

\section{Solvers in the protected natural-orbital space}\label{app:nos}

We compare SHCI and DMRG in the same natural orbitals to check the correlation beyond CCSDT before extrapolating it to the full basis. We also describe how a selected-CI wavefunction can serve as the starting state for DMRG.

\subsection{Two estimates in the same orbital space}
For Ne the 62-orbital space is small enough to compare SHCI with spin-adapted DMRG at high accuracy. Table~\ref{tab:remainder} measures each energy from CCSDT in the same orbitals. At $K=62$ the two solvers give independent estimates of the same beyond-triples correction. At $K=216$ the correction extrapolated from smaller spaces agrees with the independent full-site DMRG extrapolation within the latter's larger uncertainty. Only the variational DMRG energies in the table give upper bounds.

\begin{table}[!htbp]
\caption{Neon correlation above triples in $\mu$Ha, measured from CCSDT in the \emph{same} $K$ orbitals of the 216-site Hamiltonian. At $K=62$ the two ends of the DMRG range come from extrapolating in bond dimension (lower end) and in discarded weight as the truncation cutoff is tightened (upper end). At $K=216$ we extrapolate the last two first-sweep energies to zero discarded weight $w$ or zero clipped variance $Y_{90}$. Each nominal error bar is one fifth of the energy difference between the last calculated point and its extrapolated value. For SHCI we give the near-zero fit sensitivity, with the all-window value in parentheses. Figure~\ref{fig:ne-errors} uses the narrower windows near zero PT2.}
\label{tab:remainder}
\begin{ruledtabular}
\begin{tabular}{rll}
$K$ & Calculation & $E-E_{\rm CCSDT}(K)$\\ \hline
62 & CCSDTQ & $-112.62$\\
   & DMRG, upper bound & $-97.77$\\
   & DMRG, extrapolated & $-99.5$ to $-98.4$\\
   & SHCI, extrapolated & $-100.04\ \pm 1.74\;(\pm 13.71)$\\
92 & SHCI, extrapolated & $-102.96\ \pm 2.55\;(\pm 14.27)$\\
140 & SHCI, extrapolated & $-109.98\ \pm 2.84\;(\pm 8.56)$\\ \hline
216 & NO fit in $1/K$ & $-111.55$\\
    & Missing-correlation fit & $-107.36$\\
    & DMRG, upper bound & $+223.9$\\
    & DMRG, $w$ & $-105\ \pm 66$\\
    & DMRG, $Y_{90}$ & $-184\ \pm 82$\\
\end{tabular}
\end{ruledtabular}
\end{table}

Arrow selects a determinant $a$ when $|H_{ai}c_i|>\epsilon_1$ for any determinant $i$ in the variational state. For Ne we used $\epsilon_1=(100,30,10,5.5,4)\times10^{-5}$ Ha at $K=62$, adding $3\times10^{-5}$ Ha at $K=92$. We evaluated the semistochastic PT2 correction with final perturbative cutoff $3\times10^{-9}$ Ha.

We fit $E_{\rm var}+E_{\rm PT2}$ linearly against $E_{\rm PT2}$ at the three tightest thresholds, with sampling error at most $1\uHa$ per point. To propagate this error we vary the PT2 contribution to both coordinates together. Within a given range of thresholds we take the largest of the sampling sensitivity, the intercept standard error, and the shifts under changes of fit window and degree (linear or quadratic). Figure~\ref{fig:ne-errors} uses the fits closest to zero PT2, where the intercept requires the shortest extrapolation. At $K=92$ and 140 we use points with $|E_{\rm PT2}|$ at most four times its smallest value (four and six points, respectively). At $K=62$ only the tightest three points enter this sensitivity estimate, but DMRG gives an independent check. Table~\ref{tab:remainder} shows how much the SHCI error bars widen when looser thresholds are included. These bars measure sensitivity to numerical and fit choices.

For the 62-orbital DMRG calculation we used the perturbative noise option in block2~\cite{White2005DensityMatrix} with strength $10^{-7}$ on the first pass at each new $m$ and zero on the return pass, at cutoff $10^{-12}$. Where we continued at fixed $m$, we made two additional noise-free passes. At $m=4800$ only one bond still reached the cap. We repeated the calculation from the same state at cutoffs $10^{-11}$ and $10^{-10}$. Extrapolating the two tightest cutoffs linearly to zero total discarded weight gives the upper end of the DMRG interval in Table~\ref{tab:remainder}. Continuing the observed $m$ dependence of the remaining bond gives the lower end. The tightest three SHCI points extrapolate to within $2\uHa$ of this interval.

We also tried initializing DMRG with an SCI state. For Ne in 62 orbitals, this start reached millihartree accuracy faster than one based on the HF determinant, even including preparation time.

\subsection{How well can we estimate the full-basis Ne energy?}
For Ne we know the CCSDT energy on all 216 sites. Only the small correction beyond triples needs to be extrapolated in orbital number. We tested this extrapolation by using the two smaller natural-orbital spaces to predict the correction in 140 orbitals. The subsequent SHCI calculation gave about $5\uHa$ more correlation than predicted. Including that result shifted the estimated full-basis energy by only about the same amount.

How much confidence should we place in the $216$-site estimate? Table~\ref{tab:ne-fit} shows how it changes when we vary either the SHCI fit within each space or the extrapolation over orbital number.

\noindent\begin{minipage}{\columnwidth}
\makeatletter\def\@captype{table}\makeatother
\caption{Sensitivity of the estimated 216-site Ne ground-state energy to the fits used for the correction beyond triples. The reference energy is $-128.911766$ Ha. Shifts and uncertainties are in $\mu$Ha. The first three rows determine the nominal error bar. The last row gives our judgment of the uncertainty from continuing the orbital fit beyond the last calculated point.}
\label{tab:ne-fit}
\begin{ruledtabular}
\begin{tabular}{lr}
Fixed-space SHCI, near-zero PT2 windows & $\pm4.8$ \\
Fit in missing CCSD(T) correlation & $+4.2$ \\
Omit the smallest orbital space & $-3.2$ \\ \hline
Fixed-space SHCI, all tested windows & $\pm21$ \\
Curvature beyond 140 orbitals (judgment) & $\pm20$ \\
\end{tabular}
\end{ruledtabular}
\end{minipage}

For the nominal error bar in Fig.~\ref{fig:cc-full}, we propagate the fixed-space uncertainties with the absolute weights of the $1/K$ fit and add the larger of the two orbital-fit shifts. This gives $\pm9\uHa$. Using all SHCI windows increases the fit sensitivity to about $21\uHa$. Beyond 140 orbitals we have no SHCI result to test the curvature. Before the 140-orbital calculation we assigned $20\uHa$ as a plausible scale for this source of error. It is a judgment, separate from the measured fit sensitivities.

\par\smallskip
\noindent\rule{0.35\columnwidth}{0.4pt}\par\nobreak
\bibliography{ref}
\end{document}